\documentclass[aps,prl,superscriptaddress,twocolumn]{revtex4-2}
\usepackage{graphicx} 
\usepackage{subfigure}
\usepackage{multirow}
\usepackage{xspace}
\usepackage{fancyhdr}
\usepackage{amsmath,amssymb}
\usepackage{xcolor}

\newcommand{\tc}{$T_{\text{c}}$\xspace}

\newcommand{\mv}{MV/cm\xspace}
\newcommand{\dtheta}{$\Delta \theta$\xspace}
\newcommand{\deta}{$\Delta \eta$\xspace}

\newcommand{\cosns}{Co$_3$Sn$_2$S$_2$\xspace}

\begin{document}
\title{Terahertz-driven Nonequilibrium Dynamics of Ferromagnetism in the Magnetic Weyl Semimetal Co$_3$Sn$_2$S$_2$}

\author{Katharine~Moncrieffe}
\affiliation{Center for Quantum Phenomena, Department of Physics, New York University, New York, New York 10003, USA}
\author{Rishi~Bhandia}
\affiliation{Center for Quantum Phenomena, Department of Physics, New York University, New York, New York 10003, USA}
\author{Yuichi~Saito}
\affiliation{Center for Quantum Phenomena, Department of Physics, New York University, New York, New York 10003, USA}
\author{Jaxon Xavier Chang}
\affiliation{Department of Physics and Astronomy, University of California, Davis, California 95616, USA}
\author{Valentin~Taufour}
\affiliation{Department of Physics and Astronomy, University of California, Davis, California 95616, USA}
\author{Kota~Katsumi}
\email{kota.katsumi@nyu.edu}
\affiliation{Center for Quantum Phenomena, Department of Physics, New York University, New York, New York 10003, USA}

\begin{abstract}
Ferromagnetic Weyl semimetals provide a promising platform for controlling topological electronic properties through magnetization. Understanding their nonequilibrium magnetic dynamics is therefore essential for exploring ultrafast control of these materials. Here, we investigate the magnetization dynamics of the kagome Weyl semimetal \cosns using intense terahertz (THz) excitation and time-resolved magneto-optical Kerr spectroscopy. We identify two demagnetization processes with distinct timescales and temperature dependences. The fast demagnetization is most pronounced at low temperatures, indicating that efficient spin relaxation channels remain active near the Fermi level despite the expected suppression of spin-flip scattering due to half-metallicity. In contrast, the slow demagnetization exhibits a pronounced enhancement in amplitude and critical slowing down toward the Curie temperature. Our time-dependent Ginzburg–Landau model successfully reproduces both the enhancement of the demagnetization amplitude and the critical slowing down near the Curie temperature. Our results reveal the distinct spin relaxation and critical dynamics of magnetic order under low-energy electronic excitation, establishing THz pump-probe spectroscopy as a powerful approach to investigate nonequilibrium magnetism in topological materials.

\end{abstract}

\maketitle
\section{Introduction}
The interplay between magnetism and electronic topology offers a rich platform for emergent quantum phenomena and their control. In this regard, ferromagnetic Weyl semimetals are of particular interest because their topological band structure and associated Berry curvature can be tuned by the magnetization~\cite{Armitage2018,Nagaosa2020}. The kagome ferromagnet \cosns has emerged as a prominent example of such materials. Its magnetic Weyl phase has been established by angle-resolved photoemission spectroscopy (ARPES) and scanning tunneling spectroscopy, which revealed bulk Weyl dispersions and topological surface Fermi arcs~\cite{Liu2019MagneticWeyl,Morali2019}. The close connection between magnetism and electronic topology is manifested in magnetization-dependent band shifts~\cite{Yang2020BandShift}, the disappearance of Weyl points across the magnetic phase transition~\cite{Belopolski2021,Liu2021TopologicalTransition,Rossi2021}, and the reconstruction of the topological band structure upon magnetization reorientation~\cite{Schilberth2025}. Furthermore, the nontrivial electronic structure gives rise to a large
intrinsic anomalous Hall response not only in the DC
limit~\cite{Wang2018AHE,Liu2018AHE} but also at terahertz (THz)
and infrared frequencies~\cite{Okamura2020MO,Schilberth2023,Singh2026}. 

The intimate link between magnetization and electronic properties in \cosns has motivated efforts to achieve ultrafast optical control of its magnetic and topological states. Recent studies have demonstrated optical control of
magnetization, including all-optical magnetization
reversal~\cite{Yoshikawa2022OpticalSwitching} and transient
magnetization enhancement~\cite{Lu2024MagnetizationEnhancement}.
Beyond the control of magnetization, Floquet engineering
has been shown to induce an anomalous Hall response
even in the paramagnetic phase of \cosns~\cite{Yoshikawa2025PhotoHall}. Building on these observations, optically written magnetic domains have enabled nonvolatile and reconfigurable THz wavefront control~\cite{Yoshikawa2026Wavefront}. These advances highlight the potential of optical control in magnetic Weyl semimetals and the importance of understanding their nonequilibrium magnetization dynamics.

Nevertheless, the mechanisms governing light-induced magnetization dynamics in \cosns\ remain elusive. Previous studies have employed mid-infrared (MIR)~\cite{Yoshikawa2022OpticalSwitching} or near-infrared (NIR)~\cite{Lu2024MagnetizationEnhancement} excitation, both of which can induce interband electronic transitions and thus potentially complicate the interpretation of the observed magnetization dynamics. In contrast, THz excitation provides access to a much lower energy scale, where intraband carrier dynamics can play a more prominent role. While intense THz pulses have been shown to drive non-Ohmic currents in \cosns~\cite{Ikeda2024}, the dynamics of magnetic order under THz excitation remains unexplored.

In this Letter, we investigate the nonequilibrium magnetization dynamics of the kagome ferromagnet \cosns driven by an intense THz pulse. Time-resolved magneto-optical Kerr effect (MOKE) measurements reveal two distinct dynamical components: a fast demagnetization followed by recovery on a timescale of approximately 0.3 ps and a much slower demagnetization developing over hundreds of picoseconds. The fast component monotonically decreases in amplitude with increasing temperature and vanishes near the Curie temperature $T_{\mathrm{c}}=173$ K. The observation of ultrafast demagnetization under low-energy THz excitation indicates that efficient spin relaxation channels remain active despite the expected suppression of spin-flip scattering in half-metals. On the other hand, the slow component exhibits a pronounced enhancement in amplitude and critical slowing down near \tc. Both the amplitude and rise time of the slow demagnetization are well described by a time-dependent Ginzburg–Landau model. These results highlight the advantage of low-energy THz excitation for probing the intrinsic relaxation of magnetic order in topological semimetals while minimizing contributions from high-energy electronic excitations.


\begin{figure}[t]
	\centering
	\includegraphics[width=\columnwidth]{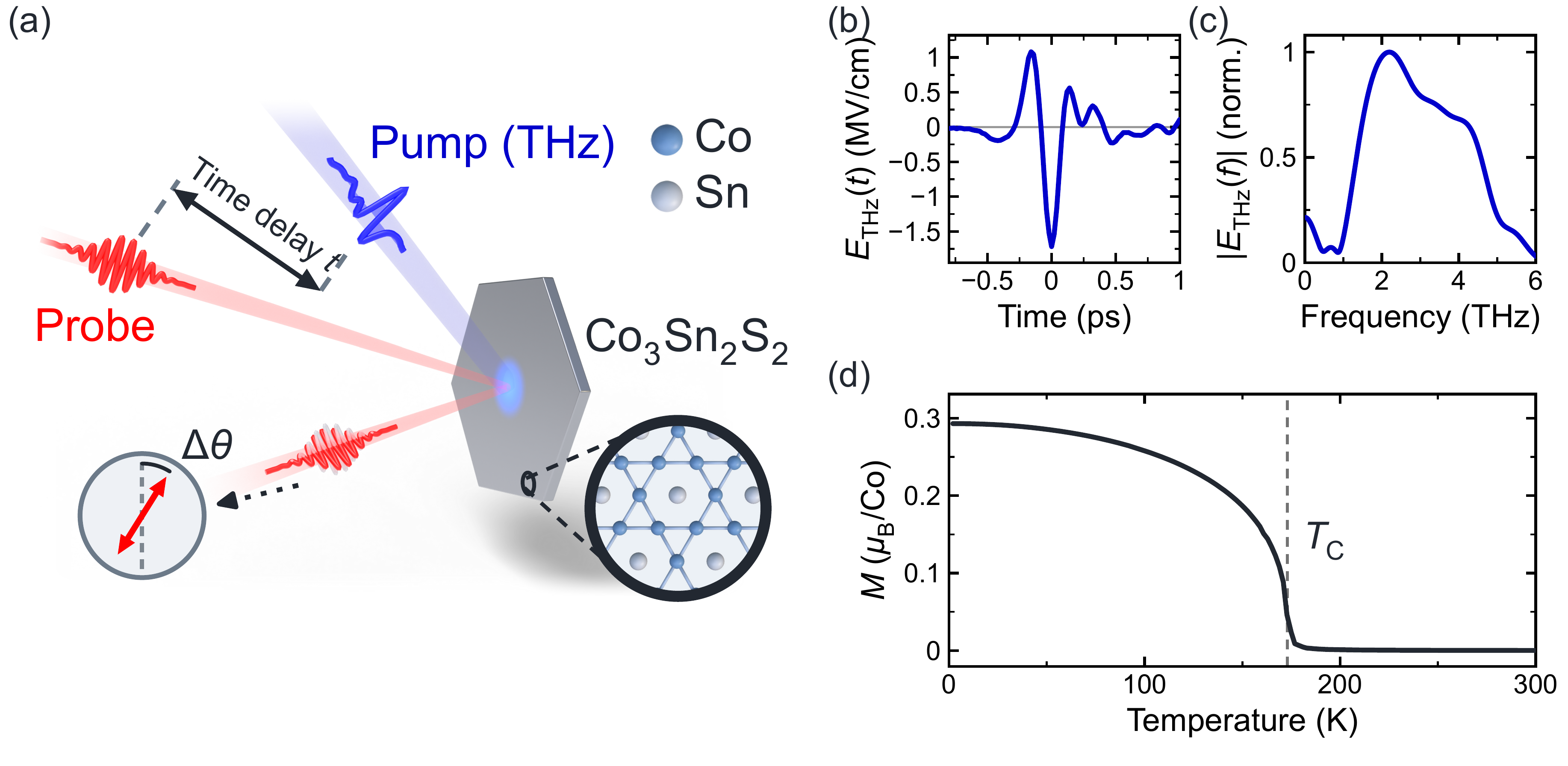}
    \caption{(a) Schematic illustration of the THz pump-optical Kerr rotation spectroscopy, including a schematic \cosns plane, on which the pump $\theta_{\text{Pump}}$ and probe polarization angles are defined relative to the sample $a$-axis. The probe polarization rotation ($\Delta \theta$) was measured as a function of delay time. (b) Time trace of the THz pump $E$-field. (c) FFT spectrum of (b). (d) Temperature dependence of the static magnetization $M$ measured under 0.1 T along the $c$-axis. }
	\label{fig1}
\end{figure}

\section{Methods}
We performed THz pump-optical Kerr rotation probe spectroscopy in \cosns, as schematically illustrated in Fig.~1(a). We generated the THz pump pulse using a nonlinear optical crystal 4-$N$,$N$-dimethylamino-4$^\prime$-$N^\prime$-methyl-stilbazolium 2,4,6-trimethylbenzenesulfonate (DSTMS) pumped by a 1500-nm pulse \cite{jazbinsek2019organic}. Figure 1(b) shows the THz electric-field waveform measured by electro-optic sampling using a 50-µm-thick GaP crystal. The THz-induced magnetic dynamics in \cosns were probed
by time-resolved MOKE measurements~\cite{Kirilyuk2010ReviewsofModernPhysics} using 50-fs optical pulses at 800~nm in the reflection geometry. We sent the reflected probe pulse to a half or quarter wave plate and separated it into horizontal ($I_x$) and vertical ($I_y$) polarizations by a Wollaston prism, and then measured the intensity difference $\Delta I = I_x - I_y$ with a balanced detector. The THz-induced change in the MOKE angle (\dtheta) and ellipticity (\deta) were evaluated as $\Delta I/[2(I_x+I_y)]$ using the half and quarter wave plate, respectively. In most measurements, the polarization angles of the THz pump and optical probe were set to $0^\circ$ and $45^\circ$, respectively, relative to the sample $a$ axis.

We determined the Curie temperature \tc of \cosns by measuring its magnetization under field cooling with 0.1~T along the sample's $c$-axis. Figure~1(d) shows the magnetization against temperature, and we determined \tc~=~173~K. Details of the sample growth are provided in the Supplemental Material \cite{sm_key}. In the THz pump-MOKE probe experiments, we applied a magnetic field of approximately 0.1~T along the $c$-axis to align the magnetic domains \cite{Shen_2023}.

\section{Results}
\begin{figure}[t]
	\centering
	\includegraphics[width=\columnwidth]{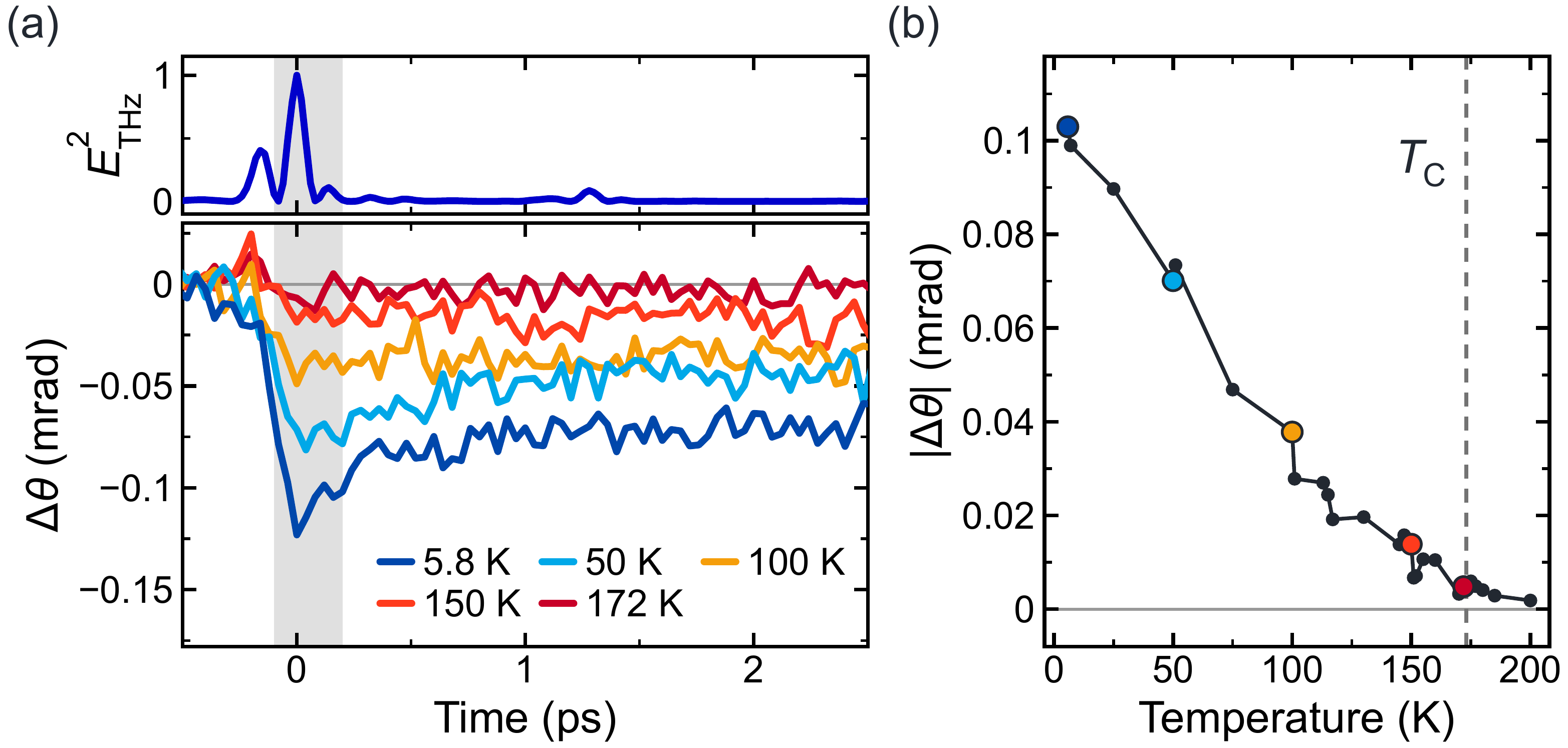}
	\caption{(a) THz-induced Kerr rotation \dtheta at representative temperatures as a function of delay time for \cosns. Top panel shows the waveform of the squared THz pump $E$-field. The gray band marks the integration window (-0.1 to 0.2 ps) used in (b). (b) Time-averaged \dtheta over this window as a function of temperature. Large symbols mark the temperatures shown in (a). }
	\label{fig2}
\end{figure}

Figure~2(a) presents the THz-induced change in the MOKE signal \dtheta of \cosns at 5.8~K. It exhibits a reduction upon THz driving and relaxes in approximately 0.3 ps, and shows longer relaxation. Let us begin with discussing the fast component. It is well established that transient MOKE signals can contain contributions from pump-induced changes in the magneto-optical coefficients in addition to genuine magnetization dynamics \cite{Kampfrath2002,Koopmans2003,Razdolski2017,Chekhov2021}. To distinguish these contributions, we compare \dtheta and \deta. As shown in Fig.~S1 in the Supplemental Material \cite{sm_key}, both signals exhibit nearly identical dynamics, indicating that the observed signals predominantly originate from ultrafast demagnetization.

To gain further insight into the origin of the fast component of \dtheta, we measured its THz fluence dependence. As shown in Fig.~S2 of the Supplemental Material, the amplitude of the fast component  scales quadratically with the peak THz $E$-field, consistent with spin relaxation following Joule heating of conduction electrons \cite{Chekhov2021}. Since the amplitude does not show saturation, we used the maximum available peak field of 1.72~\mv for the subsequent measurements.

Next, we performed temperature-dependent measurements. As shown in Fig.~2(a), the amplitude of the fast component monotonically decreases with increasing temperature. The time-averaged \dtheta over the time interval from $-0.1$ to $0.2$ ps is plotted in Fig.~2(b), showing the development of the fast component below \tc. These observations are consistent with ultrafast demagnetization driven by intense THz excitation. A similar fast demagnetization was reported under NIR excitation and attributed to spin-flip scattering \cite{Lu2024MagnetizationEnhancement}.

The fast demagnetization observed at low temperatures is particularly interesting given the half-metallic electronic structure of \cosns. First-principles calculations predict a minority-spin band gap of approximately 350~meV, and spectroscopic studies have provided evidence for its half-metallic electronic structure~\cite{Holder2009,Schnelle2013,Liu2018AHE,Wang2018AHE,Jiao2019}. In an ideal half-metal, the absence of minority-spin states near the Fermi level prohibits low-energy spin-flip scattering via the Elliott–Yafet mechanism \cite{Muller2009}. Likewise, collective transverse spin excitations via one-magnon emission are suppressed, as it also requires an electronic spin flip~\cite{Katsnelson2008}. These restrictions on spin relaxation channels are consistent with the slow demagnetization observed in half-metallic oxides such as CrO$_2$, Fe$_3$O$_4$, and La$_{0.66}$Sr$_{0.33}$MnO$_3$ \cite{Zhang2006CrO2,Muller2009,Mann2012,Carpene2013CrO2}.
In contrast, ultrafast demagnetization has been reported in the highly spin-polarized Heusler compound Co$_2$MnSi even under THz excitation~\cite{Zhang2023Heusler}.

\begin{figure}[t]
	\centering
	\includegraphics[width=\columnwidth]{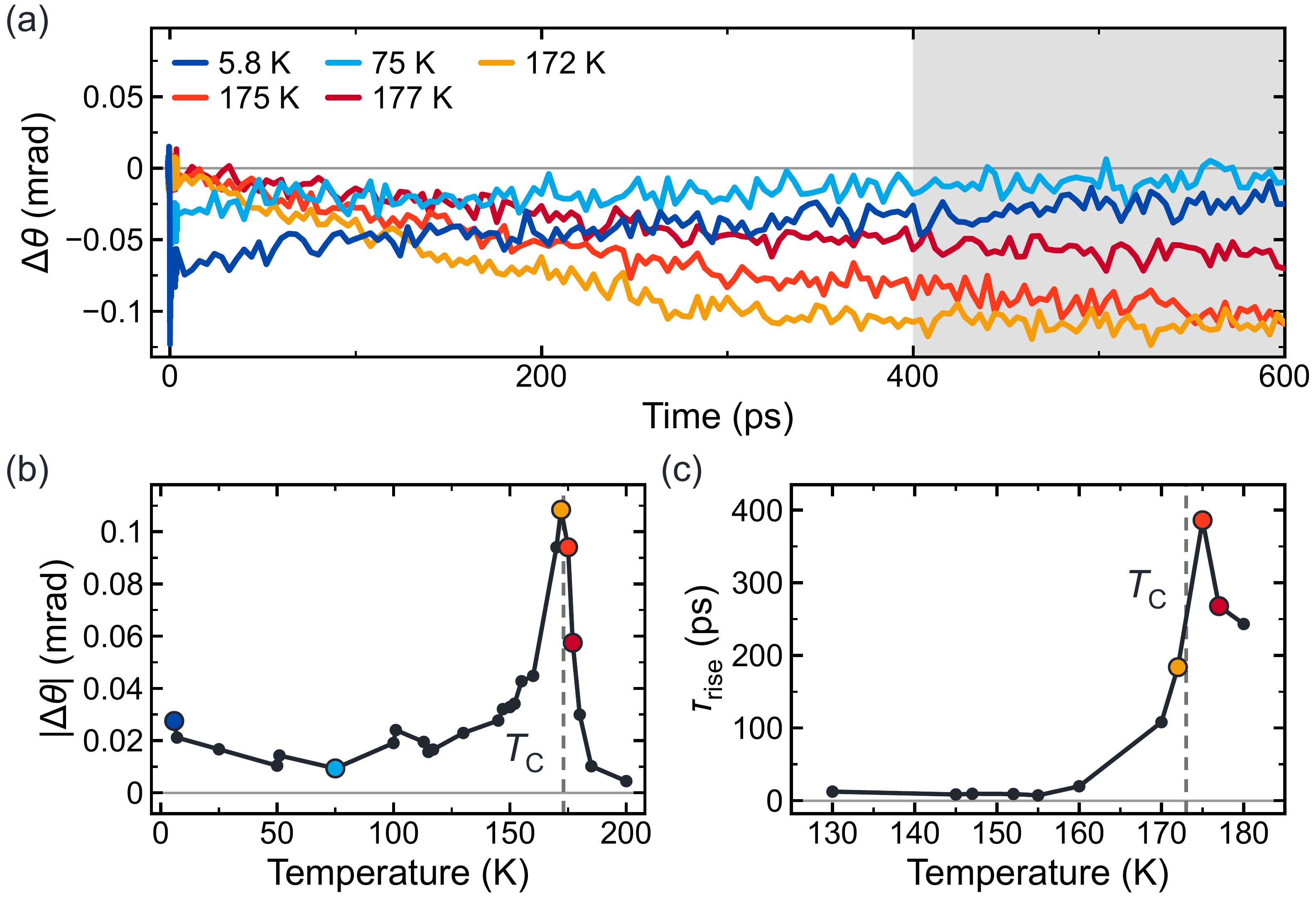}
	\caption{(a) THz-induced Kerr rotation \dtheta at representative temperatures as a function of delay time up to 600 ps for \cosns. The gray band marks the integration window (400 to 600 ps) used in (b).  (b) Temperature dependence of the averaged signal from 400 to 600 ps and (c) extracted rise time.}
	\label{fig3}
\end{figure} 

Importantly, even in half metals, electronic states at the Fermi level can acquire a minority-spin component through spin-orbit coupling, relaxing the restriction on spin-flip scattering \cite{Mavropoulos2004}. In \cosns, first-principles calculations predict that spin-orbit coupling substantially reduces the spin polarization near the Fermi level \cite{Howlader2020}. Furthermore, point-contact Andreev reflection measurements have revealed a transport spin polarization of only 20–50\% in \cosns \cite{Howlader2020}. In addition to spin–orbit coupling, thermal spin fluctuations have been proposed to induce minority-spin states at the Fermi level in \cosns, based on the observation of anomalous electron–magnon scattering in transport measurements~\cite{Rathod2022}. The presence of minority-spin spectral weight at the Fermi level enables rapid spin relaxation following THz-induced Joule heating of conduction electrons, leading to the fast demagnetization observed in our experiments.

We note that in addition to slow and fast demagnetization components, light-induced enhancement of magnetization has also been reported under NIR excitation \cite{Lu2024MagnetizationEnhancement}. However, no such enhancement is observed under THz excitation in our experiments, suggesting that high-energy electronic excitations may play a key role in the emergence of the enhanced magnetic state. Further systematic studies as a function of pump photon energy would help clarify the microscopic origin of this phenomenon.

Next, we turn to the slow demagnetization dynamics. In Fig.~3(a), we plot the THz-driven dynamics of \dtheta at longer delay times at selected temperatures. Remarkably, both the rise time and the amplitude dramatically increase as the temperature approaches \tc.  The time-averaged value of \dtheta from 400 to 600 ps is presented in Fig.~3(b) against temperature and clearly exhibits a peak at \tc, in stark contrast to the fast component in Fig.~2.

\begin{figure}[t]
	\centering
	\includegraphics[width=\columnwidth]{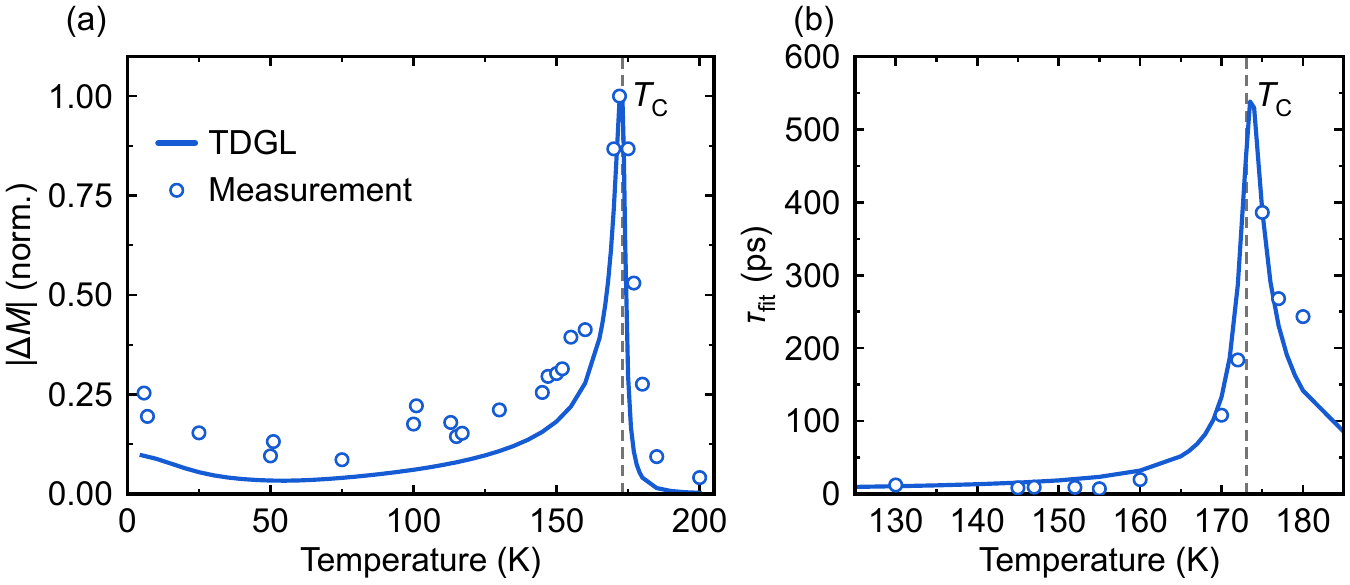}
    \caption{(a) Demagnetization amplitude $|\Delta M|$ and (b) the rise time $\tau_{\text{fit}}$ obtained by numerically solving the time-dependent Ginzburg-Landau (TDGL) model (solid blue curves). The demagnetization amplitude is normalized to its maximum value. The markers present the data shown in Fig.~3.}
	\label{fig4}
\end{figure}

To evaluate the rise time around \tc, we fit the time evolution of \dtheta with a single exponential with an offset, $\Delta\theta(t) = A + B\exp(-(t-t_0)/\tau_{\text{rise}})$, where $\tau_{\text{rise}}$ represents the rise time. While multiple components were used to describe the response in previous studies with optical excitation \cite{Lu2024MagnetizationEnhancement}, we simplify the fitting procedure by restricting our analysis to temperatures near \tc, where the slow component dominates the response of \dtheta.

The obtained rise time $\tau_{\text{rise}}$ from the fit is shown in Fig.~3(c). It shows a slowing toward the Curie temperature \tc, consistent with the critical slowing down. A slowing down of the relaxation dynamics with increasing temperature was previously reported under 800-nm optical excitation in both time-resolved MOKE~\cite{Lu2024MagnetizationEnhancement} and reflectivity measurements~\cite{Sun2021}. However, the slow demagnetization reported in Ref.~\cite{Lu2024MagnetizationEnhancement} was attributed to the half-metallicity of \cosns, and its amplitude peaks around 140~K, well below \tc. In our THz measurements, both the amplitude and rise time of the slow demagnetization exhibit pronounced maxima near \tc. Here, we show that both the amplitude and rise time of the slow demagnetization can be well reproduced by a time-dependent Ginzburg-Landau (TDGL) model.

\section{Discussion}
To describe the THz-driven magnetization dynamics, we consider the following TDGL model \cite{Hohenberg1977},
\begin{equation}
\frac{\mathrm{d}M}{\mathrm{d}t}
=-\Gamma\frac{\partial F(M,T(t))}{\partial M},
\label{eq:tdgl}
\end{equation}
where $F(M,T)$ is the phenomenological Ginzburg-Landau free energy (see Supplemental Material for details), $\Gamma$ is a kinetic coefficient and $T(t)$ represents the transient temperature at a delay time $t$ after the THz excitation. Linearizing Eq.~(\ref{eq:tdgl}) around the equilibrium magnetization $M_{\mathrm{eq}}$ yields the intrinsic relaxation rate
$\tau_M^{-1}=\Gamma(\partial^2 F/\partial M^2)_{M_{\mathrm{eq}}}$ (see Supplemental Material). For simplicity, we treated \(\Gamma\) as a temperature-independent parameter throughout the simulations.  As the free-energy curvature decreases near \tc, $\tau_M$ increases, leading to critical slowing down even for a temperature-independent $\Gamma$.

 Since the obtained rise times in the experiments are typically several hundred picoseconds, we assumed that all the absorbed pump energy was immediately converted into heat. The demagnetization rise time was obtained from the full numerical solution of Eq.~(\ref{eq:tdgl}). See Supplemental Material for the details of the numerical simulations \cite{sm_key}.

The calculated demagnetization amplitude $|\Delta M|$ and rise time $\tau_{\mathrm{fit}}$ are summarized in Fig.~\ref{fig4}. The demagnetization amplitude is normalized to unity at 173 K. Despite the simplicity of the model, both quantities show good agreement with the experimental results presented in Fig.~3. Furthermore, the TDGL model also captures the increase in the rise time with increasing THz field strength at 172~K (see Supplemental Material). These results indicate that the pronounced slowing down of the demagnetization near \tc\ can be explained by the reduced free-energy curvature without invoking a suppression of microscopic spin relaxation.

It is noteworthy that a similar slowing down of photoinduced magnetic dynamics near the magnetic transition temperature has been reported in various materials, including Sr$_2$FeMoO$_6$~\cite{Kise2000}, Ni~\cite{Roth2012}, FePt:Cu~\cite{Kimling2014}, Fe$_3$GeTe$_2$~\cite{Wang2025FGT}, and FePS$_3$~\cite{Zhang2021FePS3,Kuntu2024}. An intriguing aspect of \cosns is that the critical slowing down is clearly resolved under THz excitation but was not apparent in previous NIR pump studies~\cite{Lu2024MagnetizationEnhancement}. One possible explanation is that interband excitations induced by NIR pulses introduce additional contributions to the magneto-optical response that obscure the critical dynamics of the ferromagnetic order. Our results highlight the advantage of low-energy THz excitation in resolving the critical dynamics of magnetic order in \cosns.

\section{Conclusion}
In summary, we performed THz-pump MOKE spectroscopy to investigate the nonequilibrium magnetic dynamics of the magnetic Weyl semimetal \cosns. We observed both fast and slow demagnetization following THz excitation, with distinct temperature dependences. The fast component is most pronounced at low temperatures, challenging the conventional picture of suppressed low-energy spin relaxation based on half-metallicity. This suggests that spin-orbit-induced spin mixing may provide an efficient spin relaxation channel even deep in the ferromagnetic phase. In contrast, the rise time of the slow demagnetization increases dramatically as the temperature approaches the Curie temperature \tc, reaching several hundred picoseconds. This agrees well with critical slowing down of the magnetic order parameter described by the TDGL model. Our findings demonstrate that THz excitation provides access to intrinsic magnetization dynamics in topological semimetals by directly driving carriers near the Fermi level while minimizing high-energy interband excitations.

\section{Acknowledgment}
This work was supported by the U.S. National Science Foundation (DMR-2442520) and JST PRESTO, Japan, Grant Number JPMJPR2694. V. T. acknowledges support from the UC Davis Physics Liquid Helium Laboratory Fund.
\nocite{Arrott1967,Zhang2014,Evans2015,Pate2025,
Yan2018,Kassem2020,Niwa2019PhysicalReviewB,
Katsumi2023PhysicalReviewB}
\bibliography{Co3Sn2S2,Higgs,Cavalleri,Kimel}
\bibliographystyle{apsrev4-2}
\end{document}


\title{Terahertz-driven Nonequilibrium Dynamics of Ferromagnetism in the Magnetic Weyl Semimetal Co$_3$Sn$_2$S$_2$: Supplemental Material}

\author{Katharine~Moncrieffe}
\affiliation{Center for Quantum Phenomena, Department of Physics, New York University, New York, New York 10003, USA}
\author{Rishi~Bhandia}
\affiliation{Center for Quantum Phenomena, Department of Physics, New York University, New York, New York 10003, USA}
\author{Yuichi~Saito}
\affiliation{Center for Quantum Phenomena, Department of Physics, New York University, New York, New York 10003, USA}
\author{Jaxon Xavier Chang}
\affiliation{Department of Physics and Astronomy, University of California, Davis, California 95616, USA}
\author{Valentin~Taufour}
\affiliation{Department of Physics and Astronomy, University of California, Davis, California 95616, USA}
\author{Kota~Katsumi}
\email{kota.katsumi@nyu.edu}
\affiliation{Center for Quantum Phenomena, Department of Physics, New York University, New York, New York 10003, USA}

\maketitle

\section{Sample Growth}
Single crystals of \cosns were synthesized by solution growth
from a ternary mixture with an initial composition of Co$_{12}$Sn$_{80}$S$_8$.
The mixture was heated to $400\,^\circ\mathrm{C}$ over 2~h and held
at this temperature for an additional 2~h. It was subsequently heated to $1050\,^\circ\mathrm{C}$ over 6~h and maintained at this temperature for 10~h, followed by slow cooling to $740\,^\circ\mathrm{C}$ over 90~h.
The residual flux was removed by centrifugation, yielding shiny
hexagonal crystals. Powder X-ray diffraction indicated a hexagonal unit cell with lattice parameters $a = 5.3641$~\AA{} and $c = 13.1724$~\AA{}, consistent
with previously reported values~\cite{Shen_2023}.

\section{Comparison of \dtheta and $\Delta\eta$}
To reveal the fast component of the pump-induced changes in the MOKE response, we compare the transient Kerr rotation \dtheta and ellipticity \deta. The Kerr rotation and ellipticity in the polar MOKE geometry can be expressed to first order in the out-of-plane magnetization \(M_z\) as \cite{Chekhov2021}
\begin{align}
    \theta=a_{\theta}M_z+b_{\theta},\\
    \eta=a_{\eta}M_z+b_{\eta}.
\end{align}
Here, \(a_{\theta}\) and \(a_{\eta}\) are the magneto-optical coefficients, and \(b_{\theta}\) and \(b_{\eta}\) represent nonmagnetic contributions. To first order in the pump-induced changes, the resulting signals from magnetic origin are given by
\begin{align}
    \Delta\theta(t)=a_{\theta,0}\Delta M_z(t)
                    +M_{z,0}\Delta a_{\theta}(t),\\
    \Delta\eta(t)=a_{\eta,0}\Delta M_z(t)
                    +M_{z,0}\Delta a_{\eta}(t),
\end{align}
where the subscript 0 denotes the equilibrium value. The first term in each equation represents the change in magnetization, whereas the second term arises from pump-induced changes in the magneto-optical coefficients.

\begin{figure}[t]
	\centering
	\includegraphics[width=6cm]{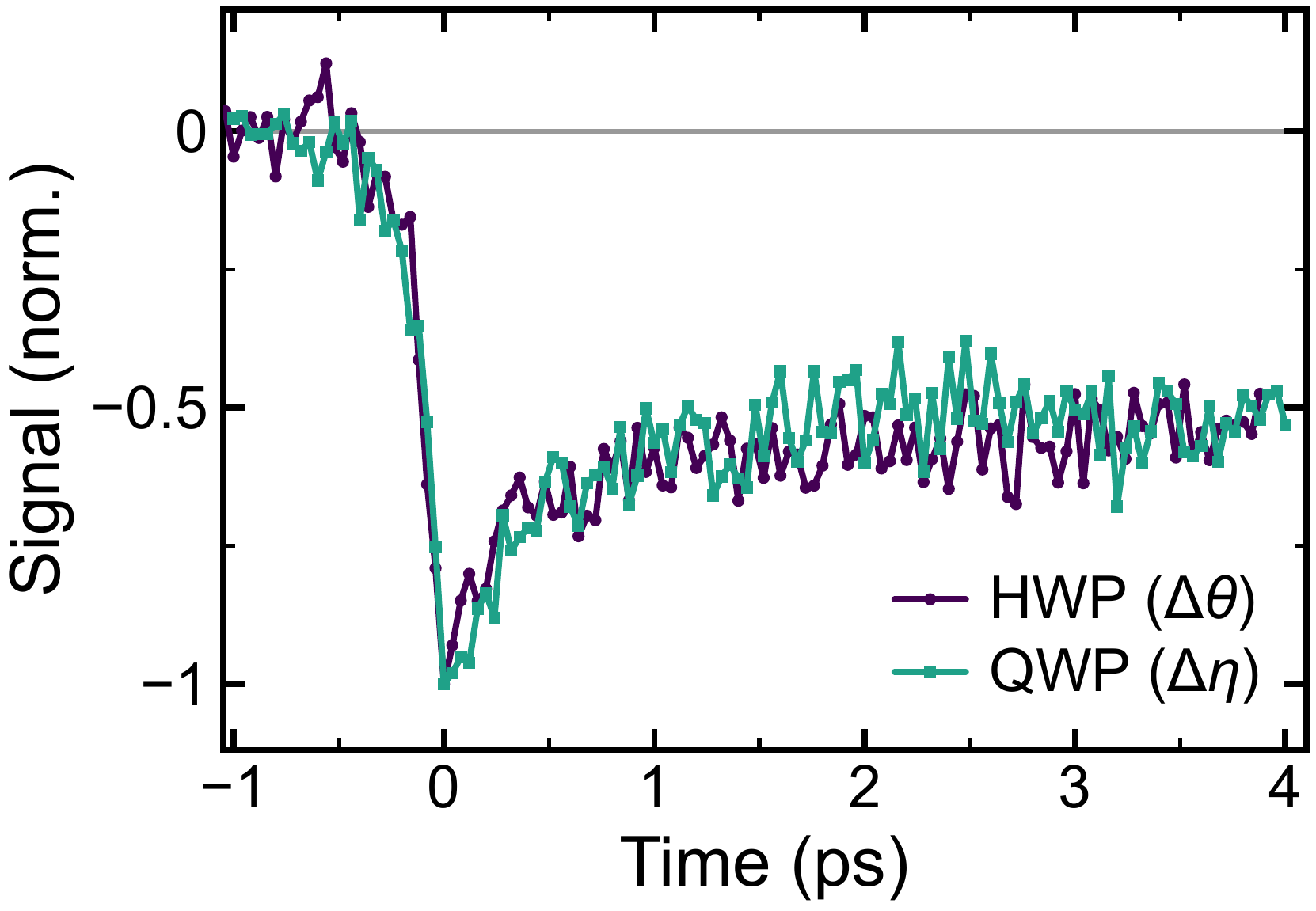}
	\caption{Comparison of normalized pump-induced \dtheta and $\Delta\eta$ measured at $T = 5.8\;\mathrm{K}$ under identical conditions.}
	\label{figS2}
\end{figure}

If the transient Kerr signals are dominated by changes in the magnetization, both \dtheta and \deta are proportional to \(\Delta M_z(t)\) and therefore exhibit identical time evolution. In contrast, pump-induced changes in the magneto-optical coefficients do not necessarily exhibit the same temporal dependence. As shown in Fig. \ref{figS2}, the normalized Kerr rotation and ellipticity exhibit identical temporal profiles, indicating that the fast component in the MOKE signals are dominated by demagnetization.

\section{Fluence dependence}
\begin{figure}[h]
	\centering
	\includegraphics[width=\columnwidth]{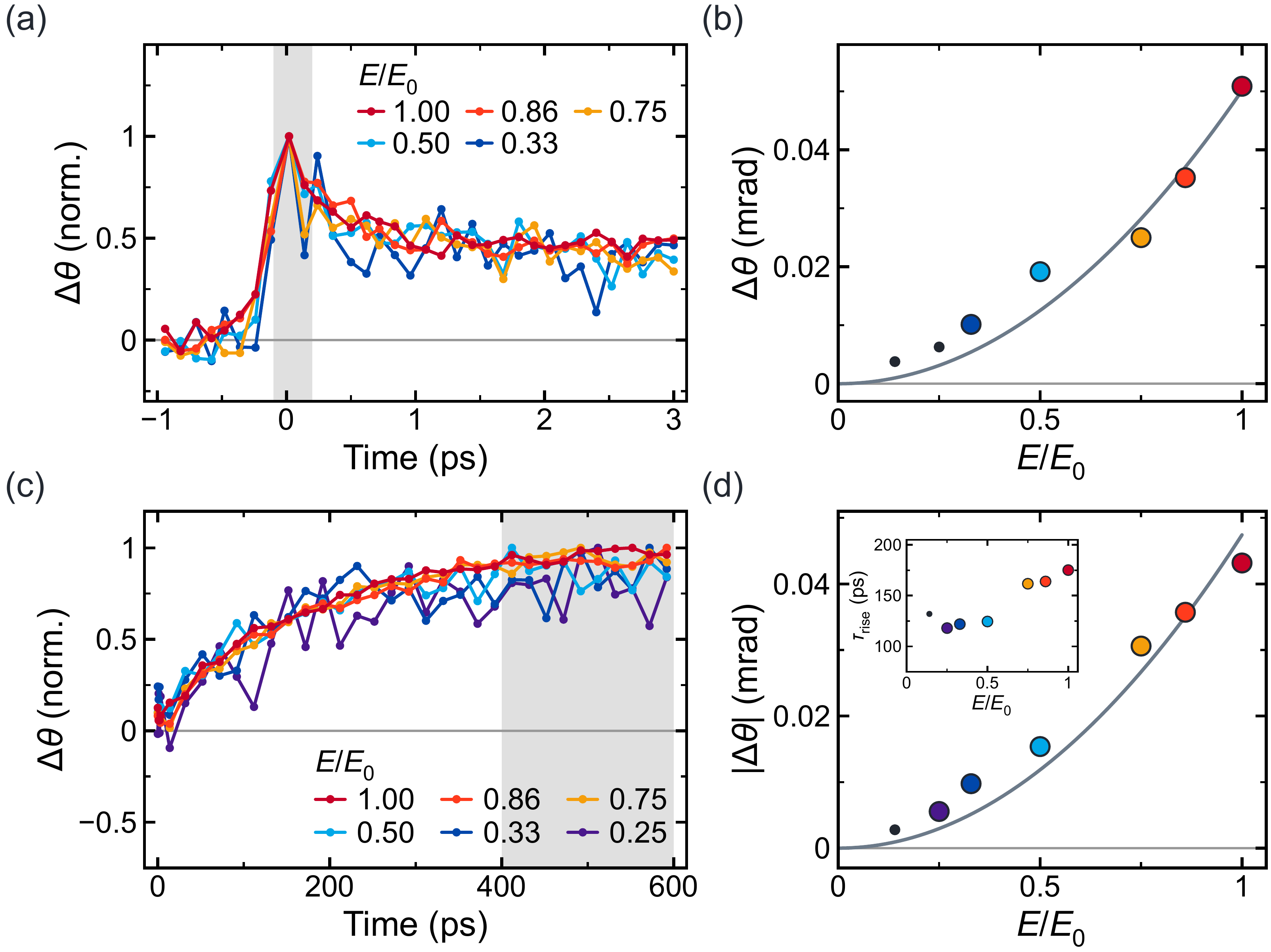}
	\caption{(a) THz-induced Kerr rotation \dtheta at different THz field strength at 77~K. The gray band marks the integration window (-0.1 to 0.2 ps) used in (b). (b) \dtheta averaged over this window as a function of THz field strength $E$. Large symbols correspond to the THz field strengths shown in (a). The solid curve represents a quadratic fit to the data. (c) The same figure as (a) but for 172~K. The gray band marks the integration window (400 to 600 ps) used in (d). (d) The same figure as (b) but for 172~K. Inset shows rise time as a function of field strength at 172~K.}
	\label{figS1}
\end{figure}

To gain insight into the mechanism of the THz-induced magneto-optical Kerr effect (MOKE) signal \dtheta, we measured \dtheta with different THz $E$-field strengths at 77 K and 172 K, as shown in Fig. \ref{figS1}. We note that the time-domain traces in Figs.~\ref{figS1}(a) and (c) are normalized to their respective maximum amplitudes. One can see that the relaxation time does not depend on the THz $E$-field strength at 77 K, whereas it increases toward higher THz $E$-field strength, consistent with the critical slowing down discussed later. In addition, the amplitude of \dtheta scales quadratically to the THz $E$-field strength without any saturation. Therefore, we attribute the fast component to spin relaxation induced by Joule heating of conduction electrons and the slow component to the relaxation of magnetic order in response to the subsequent rise in lattice temperature. In the main text, we chose the maximum THz field strength for all the measurements.

\section{Fitting procedure}
To evaluate the rise time of the pump-induced dynamics in the MOKE signal \dtheta around \tc, we fit the time evolution of \dtheta with the following fitting function: 
\begin{equation}
\Delta\theta(t) = A + B\exp(-(t - t_0) /\tau_{\text{rise}}),
\label{eq:fit}
\end{equation}
where $\tau_{\text{rise}}$ is the rise time. Here, $t_0$ was fixed at 1 ps for all the temperatures. As we mentioned in the main text, the fast dynamics with relaxation time of about 0.3 ps is suppressed at higher temperatures close to \tc, thus we employed Eq. \eqref{eq:fit} to reduce the number of free parameters in the fit. To better reproduce the experimental results, only the data after a constant time $t_{\text{cutoff}}$ was fit with Eq. \eqref{eq:fit}. The cutoff time $t_{\text{cutoff}}$ was selected to be 2 ps for temperatures between 130 and 155 K, 10 ps for temperatures between 155 and 175 K and 50 ps for temperatures above 175 K.

\begin{figure}[t]
	\centering
	\includegraphics[width=\columnwidth]{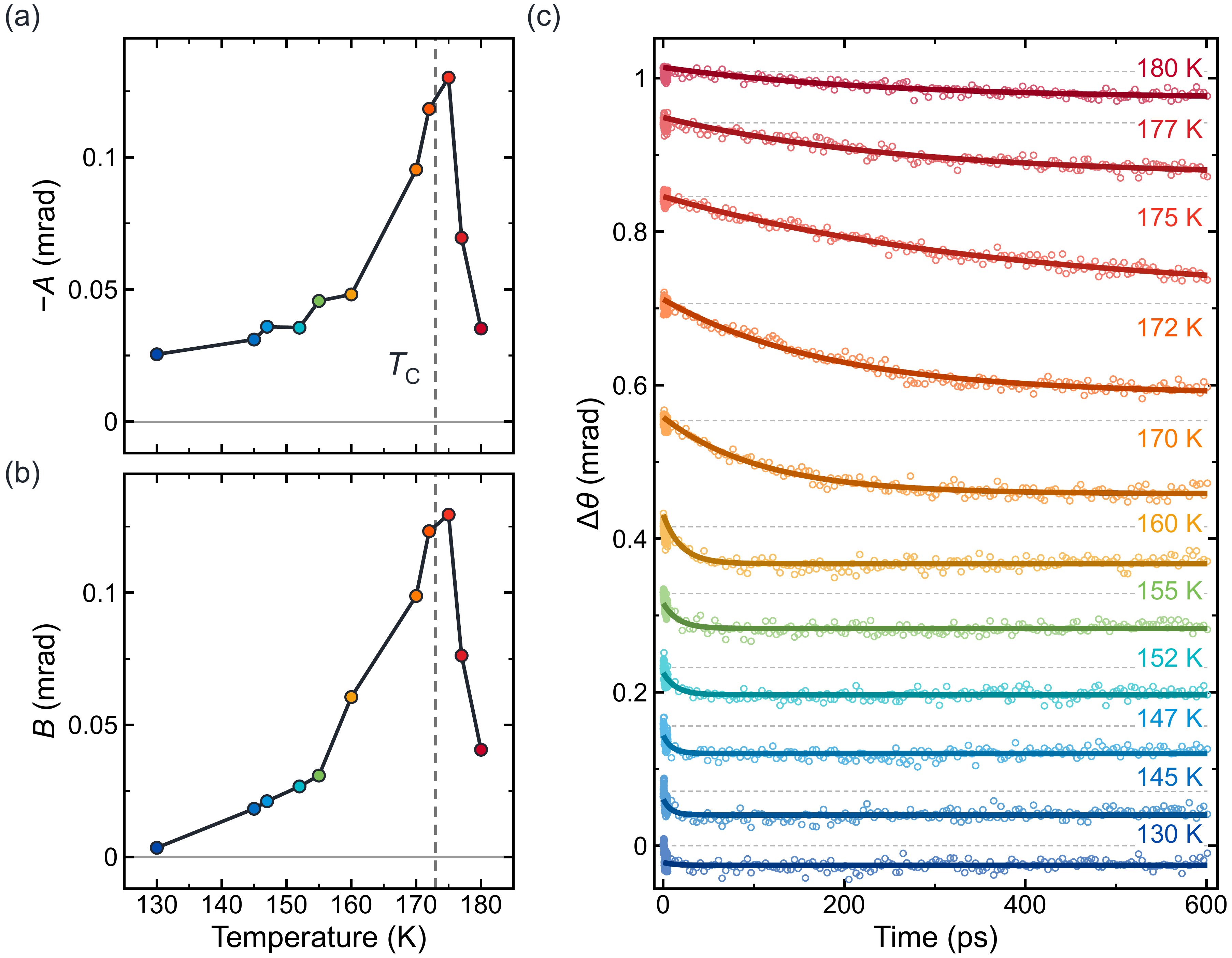}
	\caption{Amplitudes of the (a) -A and (b) B components from \eqref{eq:fit} as a function of temperature. (c) THz-induced Kerr rotation \dtheta at temperatures fit by \eqref{eq:fit} as a function of delay time for \cosns. Circles are experimental data and the solid lines are the fitted curves. The traces are vertically offset for clarity.}
	\label{figS3}
\end{figure}

Figures~\ref{figS3}(a) and (b) show the temperature dependence of the obtained fitting parameters A and B, respectively. Both components take their maximum values around \tc, consistent with the time-integrated amplitude of \dtheta shown in Fig.~3(b) in the main text. The extracted rise time, shown in Fig.~3(c) in the main text, increases as the temperature approaches \tc. We present the fitting curves to the data in Fig.~\ref{figS3}(c), showing good agreement with the data.

\section{Simulation Details}
To understand the temperature dependence of the demagnetization amplitude and rise time near \tc, we performed numerical simulations using a time-dependent Ginzburg–Landau (TDGL) model. The details of the simulations are described below.

\subsection{Static Magnetization}
We consider a phenomenological Ginzburg-Landau free energy based on the generalized magnetic equation of state by Arrott and Noakes \cite{Arrott1967,Zhang2014}. The free energy can be written as
\begin{equation}
F(M,T)=
\frac{a(T)}{2}M^2+
\frac{b}{\delta+1}|M|^{\delta+1}-hM,
\label{eq:free_energy}
\end{equation}
where $M$ is the magnetization in units of $\mu_B$ per Co atom, $a(T)$ and $b$ are the Ginzburg-Landau parameters, and $h$ is the magnetic field. The second term allows for deviations from conventional mean-field critical behavior, for which $\delta=3$.

\begin{figure}[t]
	\centering
	\includegraphics[width=8cm]{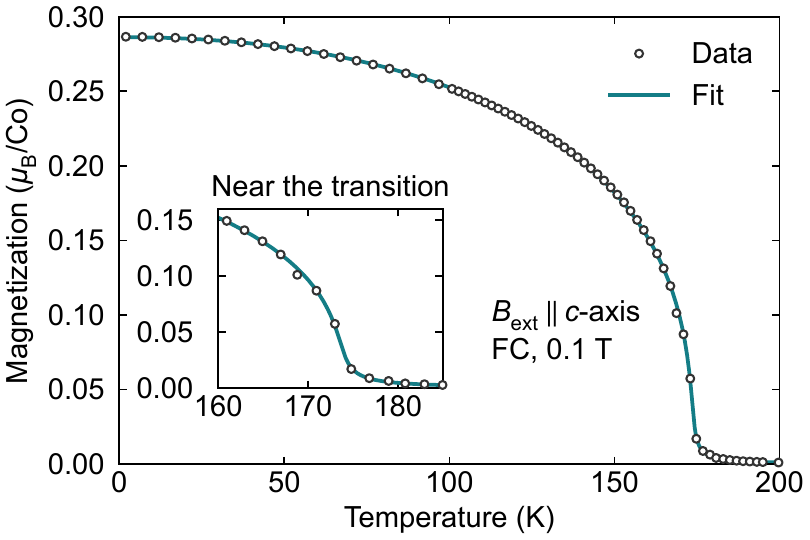}
	\caption{The fitting curve to the equilibrium magnetization against temperature. The magnetization was measured under field cooling (FC) with an external magnetic field of 0.1 T applied along the sample's $c$-axis.}
	\label{figS4}
\end{figure}

In addition, to describe the equilibrium magnetization over a broad temperature range, we adopt a phenomenological temperature dependence motivated by the Curie-Bloch magnetization law \cite{Evans2015} and expressions previously applied to \cosns \cite{Pate2025}:
\begin{equation}
a(T)=\frac{\alpha T_{\text{c}}}{p}
\left[
\left(\frac{T}{T_{\text{c}}}\right)^p-1
\right].
\label{eq:aT}
\end{equation}
Under zero magnetic field, minimization of Eq.~(\ref{eq:free_energy}) yields
\begin{equation}
M(T)=M_0
\left[
1-\left(\frac{T}{T_{\text{c}}}\right)^p
\right]^{1/(\delta-1)},
\label{eq:curie_bloch}
\end{equation}
where $M_0=(\alpha T_{\text{c}}/pb)^{1/(\delta-1)}$. While Eq.~(\ref{eq:curie_bloch}) describes the spontaneous magnetization
when $B_{\mathrm{ext}}=0$~T, the equilibrium magnetization
at a finite external magnetic field is obtained by
numerically solving $\partial F/\partial M=0$.
For $B_{\mathrm{ext}}=0.1$~T, corresponding to $h=\mu_B B_{\mathrm{ext}}/k_B=0.067$~K, the calculated magnetization
reproduces the experimental data well, as shown in
Fig.~\ref{figS4}. The obtained parameters are summarized in Table~\ref{tab:GL_parameters}. The obtained value of $\delta=3.93$ yields a critical exponent of $\beta=1/(\delta-1)=0.342$ for the spontaneous magnetization in the zero-field limit, in good agreement
with previously reported values of $\beta=0.338$--$0.356$
for \cosns~\cite{Yan2018,Kassem2020}.

\begin{table}[htbp]
\centering
\caption{Parameters used in the generalized Landau free energy
to describe the equilibrium magnetization of \cosns.
The external magnetic field is fixed at 0.1~T.}

\label{tab:GL_parameters}
\begin{tabular}{ccc}
\hline\hline
Parameter & Value & Unit \\
\hline
$T_{\text{c}}$       & 173 & K \\
$\alpha$    & 2.08               & -- \\
$b$         & $6.50\times10^{3}$ & K \\
$\delta$    & 3.93               & -- \\
$p$         & 2.15               & -- \\
\hline\hline
\end{tabular}
\end{table}

\subsection{Time-dependent Ginzburg-Landau model}
Next, we describe the nonequilibrium magnetization dynamics using the time-dependent Ginzburg-Landau (TDGL) model \cite{Hohenberg1977},
\begin{equation}
\frac{\mathrm{d}M}{\mathrm{d}t}
=-\Gamma\frac{\partial F(M,T(t))}{\partial M},
\label{eq:tdgl}
\end{equation}
where $\Gamma$ is a kinetic coefficient and $T(t)$ represents the pump-induced temperature evolution.

To illustrate the origin of critical slowing down, we consider a small deviation $\delta M(t)=M(t)-M_{\mathrm{eq}}$ from the equilibrium magnetization $M_{\mathrm{eq}}$ at temperature $T$.
Expanding the free energy around $M_{\mathrm{eq}}$ to second order in $\delta M$, we obtain
\begin{equation}
F(M,T)\simeq F(M_{\mathrm{eq}},T)
+\frac{1}{2}\kappa(T)(\delta M)^2,
\end{equation}
where $\kappa(T)$ is the curvature of the free energy at $M = M_{\mathrm{eq}}$,
\begin{equation}
\begin{aligned}
\kappa(T)
=\left.\frac{\partial^2 F}{\partial M^2}
\right|_{M=M_{\mathrm{eq}}}
=a(T)+\delta b|M_{\mathrm{eq}}|^{\delta-1}.
\end{aligned}
\end{equation}
Substituting this expression into Eq.~(\ref{eq:tdgl}) yields
\begin{equation}
\frac{\mathrm{d}\delta M}{\mathrm{d}t}
=-\Gamma\kappa(T)\delta M,
\end{equation}
which describes an exponential relaxation with a characteristic time
\begin{equation}
\tau_M(T)=\frac{1}{\Gamma\kappa(T)}.
\label{eq:tauM}
\end{equation}

In the absence of an external magnetic field, the equilibrium condition $\partial F/\partial M=0$ yields
\begin{equation}
\kappa(T)=
\begin{cases}
(\delta-1)|a(T)|, & T<T_{\text{c}},\\
a(T), & T>T_{\text{c}}.
\end{cases}
\end{equation}
Since $a(T)\simeq\alpha(T-T_{\text{c}})$ close to $T_{\text{c}}$,
the relaxation time diverges as $\tau_M\propto|T-T_{\text{c}}|^{-1}$,
giving rise to critical slowing down even for a temperature-independent $\Gamma$. In the presence of a finite external magnetic field, however, the equilibrium magnetization remains finite at $T_{\text{c}}$, preventing the free-energy curvature from vanishing and resulting in a finite relaxation time.

In our numerical simulations, we solved the full nonlinear
TDGL equation without using the linear approximation
described above. Since the demagnetization rise time near \tc reaches several hundred picoseconds, we assume that the absorbed THz energy is rapidly thermalized compared with the magnetization dynamics. We further assume that heat diffusion is negligible on this timescale, so that the temperature remains approximately constant after excitation.

\begin{figure}[t]
	\centering
	\includegraphics[width=6cm]{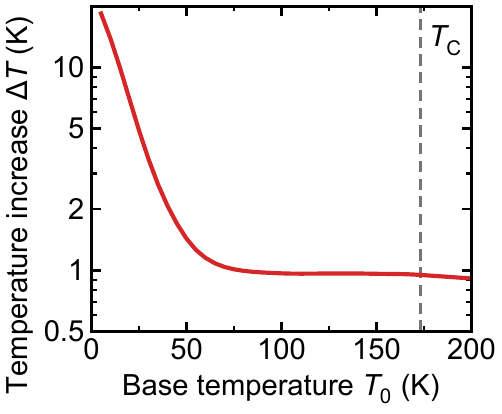}
	\caption{Pump-induced temperature increase $\Delta T$ as a function of the base temperature $T_0$, calculated using Eq.~(\ref{eq:temp}).}
	\label{figS5}
\end{figure}

The incident THz fluence was calculated from the measured
THz electric-field waveform as
\begin{equation}
F_0=\varepsilon_0 c
\int_{-\infty}^{\infty}E_{\mathrm{THz}}^2(t)\,\text{d}t,
\end{equation}
where $\varepsilon_0$ is the vacuum permittivity and $c$
is the speed of light in vacuum. For a peak electric field
of 1.72~MV/cm, we obtain $F_0=0.95$~mJ/cm$^2$.

Next, we estimated the THz-induced temperature increase from the absorbed energy density and the specific heat of \cosns. Since the THz pump beam radius is approximately 180 \microm and bigger than that of the 800-nm probe beam of 50 \microm, we assume that the temperature increase is spatially homogeneous within the probed region. The absorbed energy density at a depth $z$ from the sample
surface is given by \cite{Niwa2019PhysicalReviewB,Katsumi2023PhysicalReviewB}
\begin{equation}
I(z,T)=(1-R(T))\frac{F_0}{d_{\mathrm{pump}}(T)}
e^{-z/d_{\mathrm{pump}}(T)},
\end{equation}
where $R(T)$, $F_0$, and $d_{\mathrm{pump}}(T)$ are the
reflectance, incident pump fluence, and pump penetration
depth, respectively. For simplicity, we evaluate the optical properties at 3~THz, corresponding to the center frequency of the THz pump spectrum. The temperature-dependent reflectance $R(T)$ and
penetration depth $d_{\mathrm{pump}}(T)$ were calculated
using the Drude parameters reported in Ref.~\cite{Yang2020}. Here, we assumed that the optical conductivity in the THz frequency range is dominated by the Drude response \cite{Okamura2020MO}. The penetration depth of the THz pump pulse at 3~THz
is estimated to be approximately 510~nm at 5~K,
which is substantially larger than that of the 800-nm
probe pulse (30~nm), estimated from a
Kramers-Kronig analysis of the reflectivity spectra
reported in Ref.~\cite{Schilberth2023}. Since the probe penetration depth is much shorter than the pump penetration depth, we approximate the absorbed energy density within the probed volume by its surface value at $z = 0$, $I(0,T)=(1-R(T))F_0/d_{\mathrm{pump}}(T)$. 

Next, the specific heat was modeled as the sum of electronic and phononic contributions,
\begin{equation}
C(T)=\gamma_e T+C_{\mathrm{Debye}}(T),
\end{equation}
where $\gamma_e=10.8$ mJ mol$^{-1}$ K$^{-2}$ is the electronic specific-heat coefficient and $C_{\mathrm{Debye}}$ is the Debye phonon contribution with a Debye temperature of 369 K taken from Ref. \cite{Schnelle2013}.

For each initial temperature $T_0$, the pump-induced temperature increase $\Delta T$ was determined from energy conservation,
\begin{equation}
\int_{T_0}^{T_0+\Delta T} C(T)\mathrm{d}T
=V_m I(0,T_0),
\label{eq:temp}
\end{equation}
where $V_m$ is the molar volume and $I(0,T_0)$ is the absorbed energy density. The obtained temperature increase $\Delta T$ is presented as a function of the base temperature $T_0$ in Fig. \ref{figS5}.

\begin{figure}[t]
	\centering
	\includegraphics[width=7cm]{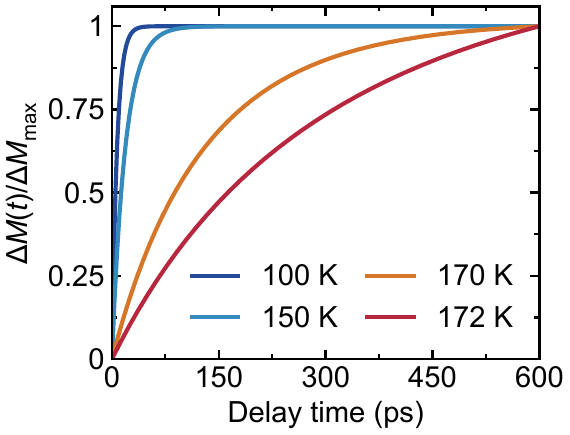}
	\caption{Time evolution of the demagnetization amplitude calculated using the TDGL model at selected base temperatures. Each curve is normalized to its maximum value.}
	\label{figS6}
\end{figure}

Using the computed $\Delta T$, we approximated the temperature evolution as a step-like increase, $T(t)=T_0+\Delta T\,\Theta(t)$, and numerically solved the TDGL equation using this temperature profile. Figure \ref{figS6} shows the time evolution of the demagnetization amplitude $\Delta M(t)$ normalized by its maximum value. Here, we chose $\Gamma = 4.2 \times10^{-4} \text{K}^{-1}\text{ps}^{-1}$ in Eq.~(\ref{eq:tdgl}) to reproduce the experimental data at 175 K, and held it fixed at all other temperatures. The rise time is evaluated by fitting the obtained curve with Eq.~(\ref{eq:fit}). The obtained rise time $\tau_{\text{fit}}$ is summarized against temperature in Fig. 4(b) in the main text, showing good agreement with the measured data.

\begin{figure}[b]
	\centering
	\includegraphics[width=7cm]{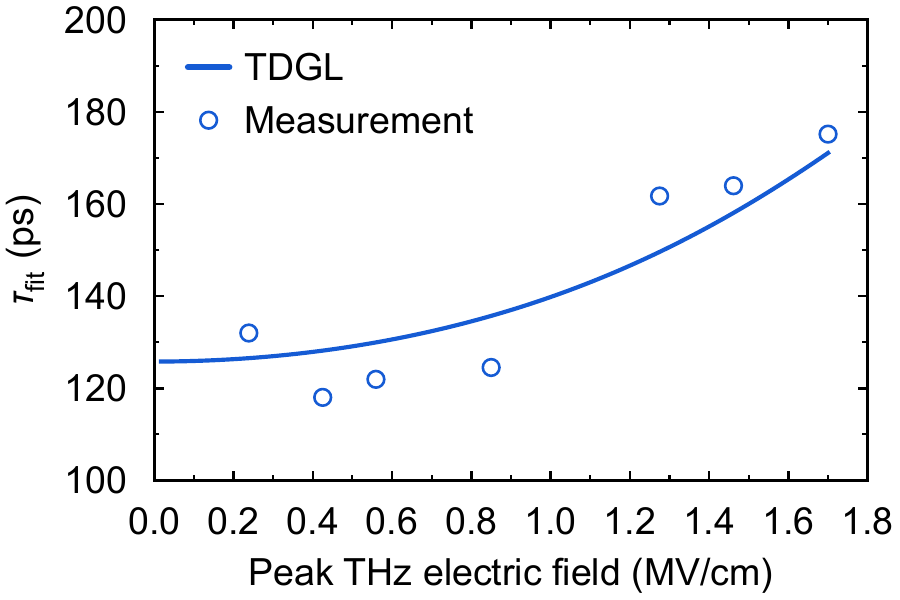}
	\caption{The rise time of the demagnetization dynamics at 172 K computed by the TDGL model (solid curve). The markers show the data.}
	\label{figS7}
\end{figure}

Finally, we computed the rise time at 172~K as a function of the THz $E$-field strength, as shown in Fig.~\ref{figS7}. Here, the kinetic coefficient was set to $\Gamma = 8.1\times10^{-4} \text{K}^{-1}\text{ps}^{-1}$. Remarkably, the TDGL model well captures the increase of the rise time toward higher THz field strength, further supporting the validity of the model.

\bibliography{Co3Sn2S2,Higgs,Cavalleri,Kimel}
\bibliographystyle{apsrev4-2}